\documentclass[journal=jctcce,manuscript=article,layout=twocolumn]{achemso}

\usepackage[T1]{fontenc}
\usepackage{amsmath,amssymb,amsthm,mathtools,bm}
\usepackage{booktabs}
\usepackage{graphicx}
\usepackage{algorithm}
\usepackage{algpseudocode}
\usepackage{xcolor}
\usepackage{tikz}
\usetikzlibrary{decorations.pathreplacing}
\usepackage[version=4]{mhchem}

\newcommand{\kket}[1]{|#1\rangle\!\rangle}
\newcommand{\bbra}[1]{\langle\!\langle #1|}
\newcommand{\Lv}{\mathcal{L}}
\newcommand{\Aee}{A_{\mathrm{ee}}}
\newcommand{\G}{\mathcal{G}}
\newcommand{\Tr}{\operatorname{Tr}}
\newcommand{\rhoss}{\rho_{\mathrm{st}}}
\newcommand{\rhoe}{\rho_{\mathrm{e}}}
\newcommand{\Pin}{P_{\mathrm{in}}}
\newcommand{\nin}{n_{\mathrm{in}}}
\newcommand{\Npsi}{N_{\psi}}

\newcommand{\subhead}[1]{\textbf{\sffamily #1}} 

\newtheorem{theorem}{Theorem}

\theoremstyle{remark}

\author{Shmuel Lorber}
\email{shmuell@post.bgu.ac.il}
\affiliation{Department of Chemistry, Ben-Gurion University of the Negev, Beer Sheva 84105, Israel}
\author{Yonatan Dubi}
\affiliation{Department of Chemistry, Ben-Gurion University of the Negev, Beer Sheva 84105, Israel}

\title{Exact Rank-One Inversion for Nonequilibrium Steady States of Source-Driven Open Quantum Networks}

\abbreviations{NESS, LH2, QCN, LU, SVD, PSO}

\begin{document}

\begin{abstract}

In many open quantum networks, the Hamiltonian and the environment are fixed, and only the state into which excitations are injected changes. Examples include the LH2 light-harvesting complex, where excitations enter at different sites, and quantum classification networks, where each input vector is a different injected state. Standard methods recompute the non-equilibrium steady state (NESS) for every injected state, and a weak source makes each calculation stiff, both resulting in increased computational cost. We show that when excitations are injected from a vacuum state into a source state $\rho_0$ and eventually return to it, the Liouvillian depends on $\rho_0$ only through a rank-one term, $\Lv=A+\gamma\kket{\rho_0}\bbra{0}$, where $A$ does not depend on the source (and hence only evaluated once). The source-specific NESS is then exactly $\rhoss=A^{-1}\rho_0/\Tr(A^{-1}\rho_0)$ (which holds if  the network has no dark or trapped states). One factorization therefore serves every source, reducing computational cost substantially. Eliminating the vacuum removes the injection rate from the matrix to be inverted, so the method is free of stiffness and stays at machine precision for injection rates sixteen orders of magnitude below the internal dynamics. The same factorization gives exact gradients of any steady-state observable at the cost of one extra solve, which opens NESS optimization to gradient-based methods. For quantum classification networks, it speeds up training by up to $\sim$350-fold relative to the published null-space route (a dense SVD for every input), and by up to 39-fold relative to a sparse direct solve for every input.

\end{abstract}

\section{Introduction}

Many open quantum systems operate under a weak and continuous source of excitations. Excitations are injected into a network, travel through it and eventually leave, and the relevant object is the nonequilibrium steady state (NESS) that this process establishes.\cite{Lindblad1976,GKS1976,BreuerPetruccione} 
Often the network itself, described by its Hamiltonian and its coupling to the environment, is fixed, and one is interested in a situation where the system is excited many times, and the excitations differ from one another (either in position or in composition).
Standard methods recompute the NESS for every injected state,\cite{Nation2015,QuTiP2,Weimer2021} and a weak source also makes the calculation stiff. In the light-harvesting complex LH2 under sunlight, for instance, the injection rate is $14~\mathrm{s^{-1}}$, while the internal dynamics take picoseconds.\cite{ZerahHarush2023}

In this paper we show that, for a broad class of such networks, the dependence of the NESS on the injected state is exact and simple. When excitations are injected from a vacuum (ground) state into a source state $\rho_0$ and eventually return to the vacuum, the Liouvillian depends on $\rho_0$ only through a rank-one term, $\Lv(\rho_0)=A+\gamma\kket{\rho_0}\bbra{0}$, where $\gamma$ is the injection rate and $A$ does not depend on $\rho_0$. Our main result, Theorem~\ref{thm:main}, states that the NESS is then $\rhoss=A^{-1}\rho_0/\Tr(A^{-1}\rho_0)$, if and only if the steady state is unique and has a nonzero vacuum population. Physically, this means that every excitation eventually leaves the network, i.e., the network has no dark or trapped states. Since $A$ is the same for every source, a network that meets this condition for one injected state meets it for all of them. Put simply, $A$ is only calculated once. 

The vacuum-injection architecture is common in chemical and charge-transport processes and is widely used to model them. Examples include photosynthetic complexes under weak incoherent light, with the ground state as the vacuum~\cite{BrumerShapiro2012,Jesenko2013,YangCao2020,Jankovic2020,ZerahHarush2023}; molecules pumped by incoherent light into a coherent superposition of excited states~\cite{TscherbulBrumer2014,Dodin2016}; biomimetic photocells and other quantum heat engines~\cite{Dorfman2013,Svidzinsky2011,DorfmanXuCao2018,KalaeeWacker2021}; quantum dots and molecular junctions in the large-bias, strong Coulomb-blockade limit, with the empty dot as the vacuum~\cite{GurvitzPrager1996,StoofNazarov1996,Brandes2005}; and radical-pair recombination~\cite{Lewis2016}.

Previous studies have shown that for a single excitation created at $t=0$, the mean trapping time and the trapping efficiency are given by the inverse of the Liouvillian restricted to the excited manifold.\cite{CaoSilbey2009,Wu2012} For a process reset at random times to a fixed state, the stationary state follows from a rank-one update of the generator, but resets occur from any state rather than by injection from a vacuum.\cite{Rose2018} The outputs of a quantum extreme learning machine reduce to an effective measurement on the input state.\cite{Innocenti2023} 

A related ``pay-once'' approach by Nagib and Walker\cite{NagibWalker2025} gives the NESS for all values of a scalar parameter of the dynamics, through an expression that resembles Eq.~\eqref{eq:ness}. Their method obtains the response of the system to a scalar perturbation from a reference steady state, the NESS of the unperturbed generator $L_0$ (denoted $\rho_0$ in Ref.~\citenum{NagibWalker2025}; not to be confused with our source state). This reference state is computed only once, hence ``pay once''. However, the method requires $\rho_{\mathrm{ref}}$, the Drazin inverse of $L_0$, and a diagonalizability assumption. Its generalization to a vector perturbation (App.~B2 of Ref.~\citenum{NagibWalker2025}), which is what a change of injected state amounts to, requires a new inversion for every perturbation vector: the result remains exact, but the speedup may be lost without an added treatment, such as the rank-one structure we identify here. In our method, the variable is the injected state itself. One LU factorization of $A$, followed by a pair of triangular solves per source, gives the NESS for any number of sources, with no reference steady state, no generalized inverse and no diagonalizability assumption.

To our knowledge, an exact expression for the NESS as a function of the injected state, with a necessary and sufficient condition, has not been given before. In addition, we give two further conditions under which the vacuum can be eliminated. This removes the stiffness caused by weak injection: the method stays at machine precision for injection rates sixteen orders of magnitude below the internal dynamics, well beyond the ratio of $\sim\!10^{-12}$ found in photosynthetic complexes such as LH2 (Section~\ref{sec:validation}).

The rest of the paper is organized as follows. Section~\ref{sec:theory} describes the theory and proves the central theorem. Section~\ref{sec:validation} validates the method on random networks, Section~\ref{sec:qcn} uses it to train quantum classification networks with exact gradients, and Section~\ref{sec:discussion} concludes.


\section{Theory}\label{sec:theory}\label{sec:model}\label{sec:rankone}

Consider a network of $N$ sites in the single-excitation manifold, together with a vacuum state $|0\rangle$ in which no excitation is present, so that the Hilbert space has dimension $d=N+1$. We denote by $P_0=|0\rangle\langle0|$ and $P_{\mathrm{e}}=1-P_0$ the projectors on the vacuum and on the sites. The density matrix obeys the Lindblad equation\cite{Lindblad1976,GKS1976}
\begin{equation}
\begin{gathered}
\dot\rho=\Lv\rho=-i[H,\rho]+\sum_k\mathcal{D}[V_k]\rho,\\
\mathcal{D}[V]\rho=V\rho V^\dagger-\tfrac12\{V^\dagger V,\rho\},
\end{gathered}
\label{eq:lindblad}
\end{equation}
with $\hbar=1$. In Liouville space an operator $X$ is a vector $\kket{X}$ with inner product $\bbra{Y}X\rangle\!\rangle=\Tr(Y^\dagger X)$, and a superoperator is a $D\times D$ matrix, $D=d^2$ (i.e. squared the size of the Hilbert space). We write $\bbra{0}\equiv\bbra{P_0}$, so that $\bbra{0}\rho\rangle\!\rangle=\langle0|\rho|0\rangle$ is the vacuum population, and $\bbra{I}$ for the trace functional. Trace preservation of $\Lv$ means $\bbra{I}\Lv=0$. $H$ and all jump operators $V_k$ are time independent, so the NESS is the stationary state of a fixed generator, $\mathcal{L}\rho_{\mathrm{st}} = 0$.

Three structural assumptions define the model of interest. Only the first is needed for the rank-one structure; the other two are introduced where they are first used.
\begin{enumerate}
\item[(M1)] Excitations are injected from the vacuum, a single reservoir state, into the sites by an incoherent (dissipative) process rather than a coherent drive. Every injection jump operator therefore has the form $V_k=P_{\mathrm{e}}V_kP_0$, $k\in\mathrm{inj}$. Any such set can be written, without loss of generality, as $V_k=\sqrt{\gamma p_k}\,|\psi_k\rangle\langle0|$, $k\in\mathrm{inj}$, which defines the injection rate $\gamma$ and the source state $\rho_0=\sum_kp_k|\psi_k\rangle\langle\psi_k|$, with $\Tr\rho_0=1$. Note that $\rho_0$ itself may be a coherent superposition of sites.
\end{enumerate}
This covers incoherent injection into a single site or eigenstate, as in the LH2 model of Ref. ~\citenum{ZerahHarush2023} ($V_{\mathrm{inj}}=\sqrt{\gamma}\,e^\dagger_{\alpha}$), coherent injection into a superposition of sites, as in the quantum classification network (QCN) ($V_{\mathrm{inj}}=\sqrt{\gamma}\sum_i\psi(i)c_i^\dagger$),\cite{Lorber2024} and any incoherent mixture of the two. The sites on which $\rho_0$ may be supported are the \emph{input} sites; there are $\nin$ of them, and $\Pin$ is the projector onto them.

Summing the injection dissipators over $k$ gives
\begin{equation}
\sum_{k\in\mathrm{inj}}\mathcal{D}[V_k]\rho=\gamma\,\langle0|\rho|0\rangle\,\rho_0-\frac{\gamma}{2}\{P_0,\rho\},
\label{eq:injection}
\end{equation}
where we used $\sum_kp_k=1$. The first term is the only place where $\rho_0$ appears. Collecting the rest of Eq.~ \ref{eq:lindblad} into a superoperator $A$ yields
\begin{equation}
\begin{gathered}
\Lv(\rho_0)=A+\gamma\,\kket{\rho_0}\bbra{0},\\
A=-i[H,\cdot\,]+\sum_{k\notin\mathrm{inj}}\mathcal{D}[V_k]-\frac{\gamma}{2}\{P_0,\cdot\,\},
\end{gathered}
\label{eq:rankone}
\end{equation}
where $\kket{\rho_0}$ is the vectorized source state. The Liouvillian is therefore a rank-one update of a matrix that does not know which state is injected. The NESS satisfies $\Lv\rhoss=0$, i.e., $A\rhoss=-\gamma\,\langle0|\rhoss|0\rangle\,\rho_0$. If $A$ can be inverted, $\rhoss$ is proportional to $A^{-1}\rho_0$, and normalization fixes the constant. The theorem below states exactly when this is allowed. Besides (M1) and trace preservation, it uses three conditions:
\begin{enumerate}
\item[(i)] the vacuum is populated in the steady state, $p_0=\langle0|\rhoss|0\rangle\neq0$;
\item[(ii)] the source is normalized, $\Tr\rho_0=1$;{\renewcommand{\thefootnote}{*}\footnote{This holds for any density matrix; we list it because the proof uses it explicitly.}\addtocounter{footnote}{-1}}
\item[(iii)] the steady state of $\Lv$ is unique.
\end{enumerate}

\begin{theorem}\label{thm:main}
Let $\Lv=A+\gamma\kket{\rho_0}\bbra{0}$ with $\gamma>0$ and $\Tr\rho_0=1$ [condition (ii)]. Then $A$ is invertible if and only if $\Lv$ has a unique steady state $\rhoss$ [condition (iii)] and its vacuum population $p_0=\langle0|\rhoss|0\rangle$ is nonzero [condition (i)]. In that case
\begin{equation}
\rhoss=\frac{A^{-1}\rho_0}{\Tr(A^{-1}\rho_0)}.
\label{eq:ness}
\end{equation}
\end{theorem}

\begin{proof}
($\Leftarrow$) Let $Ax=0$. Then $\Lv x=\gamma\,\rho_0\,\bbra{0}x\rangle\!\rangle$. Applying the trace functional, which annihilates $\Lv$ from the left due to trace preservation of $\Lv$, gives $0=\gamma\Tr(\rho_0)\,\bbra{0}x\rangle\!\rangle=\gamma\,\bbra{0}x\rangle\!\rangle$, so $\bbra{0}x\rangle\!\rangle=0$. Hence $\Lv x=0$, and by uniqueness $x=\alpha\rhoss$ for some scalar $\alpha$. But then $0=\bbra{0}x\rangle\!\rangle=\alpha p_0$, and since $p_0\neq0$ we find $\alpha=0$. Thus $\ker A=\{0\}$.

($\Rightarrow$) Let $A$ be invertible and $\Lv x=0$. Then $x=-\gamma\,\bbra{0}x\rangle\!\rangle\,A^{-1}\rho_0$, so every steady state is proportional to $A^{-1}\rho_0$. Since a Lindblad generator always has at least one steady state, it is unique and given by Eq.~ \ref{eq:ness}. Its vacuum population cannot vanish, because $x\neq0$ requires $\bbra{0}x\rangle\!\rangle\neq0$.
\end{proof}

Two remarks follow. First, $A$ does not depend on $\rho_0$, so the condition of Theorem~\ref{thm:main} is a property of the network, not of the source: if it holds for one injected state, it holds for all of them. Second, applying $\bbra{I}$ to Eq.~ \ref{eq:rankone} gives $\bbra{I}\Lv=\bbra{I}A+\bbra{I}\gamma\kket{\rho_0}\bbra{0}=0$, hence $\bbra{I}A=-\gamma\bbra{0}$, and therefore $\gamma\,\bbra{0}A^{-1}X\rangle\!\rangle=-\Tr X$ for any operator $X$. For $X=\rho_0$ this is the matrix determinant lemma statement $\det\Lv=\det A\,(1+\gamma\bbra{0}A^{-1}\rho_0\rangle\!\rangle)=0$, as it must be for a trace-preserving generator.

Physically, conditions (i) and (iii) together mean that every excitation eventually leaves the network. The network reaches the vacuum only when an excitation leaves, and it leaves the vacuum only through injection. If every excitation eventually leaves, the network keeps returning to the vacuum, waits there for the next injection, and starts afresh from $\rho_0$ each time. Its steady state is then unique and has $p_0\neq0$. The condition of Theorem~\ref{thm:main} is therefore that the network has no dark or trapped states.

\begin{figure*}[!tbp]
\centering
\includegraphics[width=\textwidth]{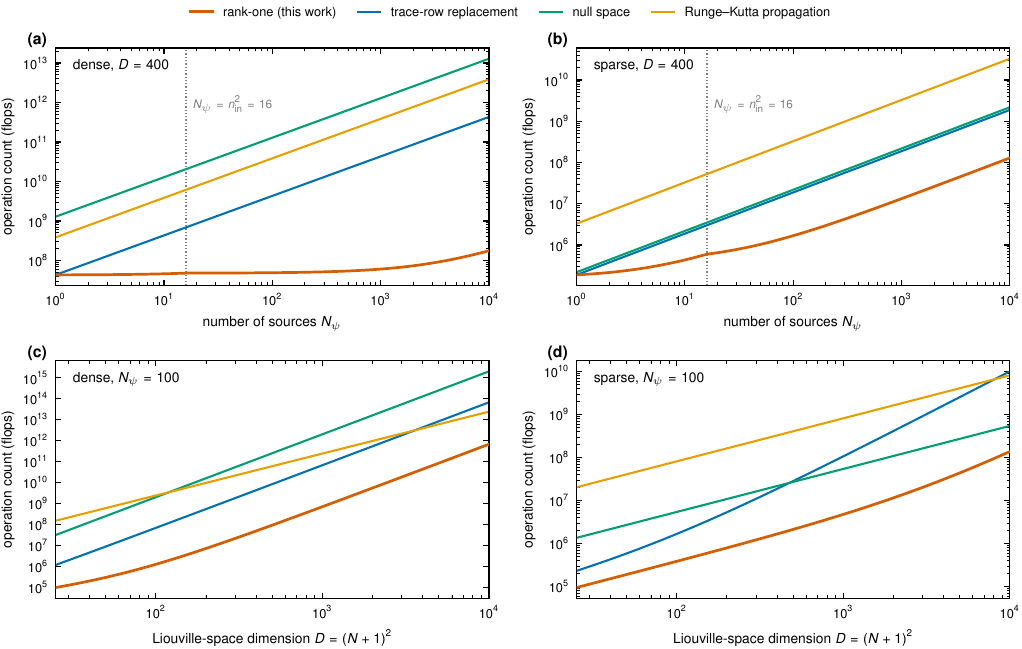}
\caption{Operation-count model for computing the NESS of $\Npsi$ sources (log--log). (a) Dense and (b) sparse linear algebra versus the number of sources at $D=400$, $\nin=4$. (c) Dense and (d) sparse versus the Liouville-space dimension $D=(N+1)^2$ at $\Npsi=100$. The rank-one curve saturates at $\Npsi=\nin^2=16$ (dotted line), since $\nin^2$ basis solves span every source on the input sites. Constants are listed in Section~\ref{si:numerics}.}
\label{fig:model}
\end{figure*}

\subhead{Computational cost.} Table~\ref{tab:cost} and Figure~\ref{fig:model} compare the cost with the standard routes. Null-space methods (eigen- or singular-value decomposition (SVD) of $\Lv$) and trace-row replacement repeat a full calculation for every source, because $\Lv$ changes with $\rho_0$; time propagation also needs more steps as the rates spread apart. The rank-one route pays for one factorization and then a pair of triangular solves per source, and it saturates at $\nin^2$ solves, after which new sources are combinations of stored solutions (see Section~\ref{si:algorithm} for the full algorithm). The gain is largest for dense linear algebra; for sparse matrices it is smaller, because a sparse solve is itself cheap [Figure~\ref{fig:model}(a,b)]. At fixed $\Npsi$, it is roughly a constant factor in system size [Figure~\ref{fig:model}(c,d)].

\begin{table*}[tb]
\caption{Leading operation counts for computing the NESS for $\Npsi$ sources. Dense case; $D=(N+1)^2$ is the Liouville-space dimension and $A$ has dimension $N^2<D$. Sparse estimates and all constants are given in Section~\ref{si:numerics}.}
\label{tab:cost}
\small
\begin{tabular}{lll}
\toprule
method & one-time cost & cost per source \\
\midrule
null space (eig/SVD of $\Lv$) & -- & $O(D^3)$, ${\sim}20D^3$ \\
trace-row replacement (LU of $\Lv$) & -- & $\tfrac23D^3$ \\
time propagation (Runge--Kutta) & -- & $q_{\mathrm{RK}}\times$ matrix--vector products \\
rank-one, this work & $\tfrac23N^6$ (LU of $A$) & $2N^4$ (first $\nin^2$ sources), then $2\nin^2N^2$ \\
rank-one, observables only & $\tfrac23N^6+2\min(\nin^2,N_O+1)\,N^4$ & $O(\nin^2)$ \\
\bottomrule
\end{tabular}
\end{table*}

\subhead{Vacuum elimination.} Eliminating the vacuum separates the injection rate from the dynamics inside the network. This needs two further assumptions on the remaining terms of $\Lv$.
\begin{enumerate}
\item[(M2)] Apart from injection, every jump operator either acts within the sites, $V_k=P_{\mathrm{e}}V_kP_{\mathrm{e}}$ (dephasing $\sqrt{\gamma_\phi}\,|i\rangle\langle i|$, incoherent transfer or internal conversion $\sqrt{w_{ij}}\,|i\rangle\langle j|$), or takes an excitation from the sites to the vacuum, $V_k=P_0V_kP_{\mathrm{e}}$ (extraction to a sink, radiative or nonradiative recombination, $\sqrt{\kappa_j}\,|0\rangle\langle j|$). We denote the index sets of these two classes by $\mathrm{int}$ (internal) and $\mathrm{exit}$; together with $\mathrm{inj}$ from (M1), they partition all jump operators.
\item[(M3)] The Hamiltonian does not mix the vacuum with the sites, $H=H_{\mathrm{e}}+\epsilon_0P_0$, where $H_{\mathrm{e}}=\sum_{ij}h_{ij}|i\rangle\langle j|$ acts on the sites.
\end{enumerate}

Under (M1)--(M3), no process in $A$ creates an excitation from the vacuum (that process is the rank-one term), and no process creates vacuum--site coherences from populations.
Ordering Liouville space into the vacuum population $p_0$, the excited block $\rho_{\mathrm e}$ and the vacuum--site coherences $X$, $A$ is therefore block upper-triangular (Figure~\ref{fig:blocks}):
\begin{equation}
\begin{split}
\Lv={}&\underbrace{-\gamma\,\kket{0}\bbra{0}+\kket{0}\bbra{K}+\Aee+A_{\mathrm{c}}}_{A}\\
&+\gamma\,\kket{\rho_0}\bbra{0}.
\end{split}
\label{eq:Lblocks}
\end{equation}
The excited block $\Aee$ generates the evolution of an excitation inside the network until it leaves, $K$ is the total exit operator, and $A_{\mathrm c}$ acts on the coherences, which are never driven and vanish in the NESS (Eq.~ \ref{eq:Aee}, Section~\ref{si:vacuum}). $\Aee$ is invertible whenever $A$ is. Projecting $\Lv\rhoss=0$ onto the excited block\cite{albert2016geometry} and normalizing gives (Section~\ref{si:vacuum})
\begin{equation}
\begin{gathered}
\rhoe=\frac{\G\rho_0}{\Tr(\G\rho_0)+1/\gamma},\\
p_0=\frac{1/\gamma}{\Tr(\G\rho_0)+1/\gamma},\\
\G\equiv(-\Aee)^{-1}.
\end{gathered}
\label{eq:vacelim}
\end{equation}
$\Aee$ contains neither the source, nor the vacuum, nor $\gamma$. The injection rate enters only through the scalar normalization. One factorization of $\Aee$ therefore serves every source and every value of $\gamma$, and it does not become stiff as $\gamma\to0$, unlike $A$, whose vacuum entry $-\gamma$ vanishes in that limit (Sections \ref{sec:validation} and SI Sec.~\ref{si:algorithm} ).

\begin{figure}[t]
\centering
\begin{tikzpicture}[font=\small, blk/.style={draw, line width=0.5pt}]
\colorlet{injc}{red!70!black}
\def\wv{0.85} \def\we{2.6} \def\wc{1.2}
\pgfmathsetmacro{\W}{\wv+\we+\wc}
\filldraw[blk, fill=gray!15] (0,\W) rectangle (\wv,\W-\wv);
\node[font=\footnotesize] at (\wv/2,\W-\wv/2) {$-\gamma$};
\filldraw[blk, fill=gray!30] (\wv,\W) rectangle (\wv+\we,\W-\wv);
\node at (\wv+\we/2,\W-\wv/2) {$\bbra{K}$};
\filldraw[blk, fill=blue!15] (\wv,\W-\wv) rectangle (\wv+\we,\wc);
\node at (\wv+\we/2,\wc+\we/2) {$\Aee$};
\filldraw[blk, fill=gray!8] (\wv+\we,\wc) rectangle (\W,0);
\node at (\wv+\we+\wc/2,\wc/2) {$A_{\mathrm{c}}$};
\filldraw[blk, draw=injc, fill=red!22] (0,\W-\wv) rectangle (\wv,\wc);
\node[injc, font=\footnotesize, align=center] at (\wv/2,\wc+\we/2) {$\gamma$\\[2pt]$\kket{\rho_0}$};
\foreach \p in {(\wv+\we+\wc/2,\W-\wv/2),(\wv+\we+\wc/2,\wc+\we/2),(\wv/2,\wc/2),(\wv+\we/2,\wc/2)}
\node[gray] at \p {$0$};
\draw[line width=0.8pt] (0,0) rectangle (\W,\W);
\draw[gray!60] (\wv,0)--(\wv,\W) (\wv+\we,0)--(\wv+\we,\W) (0,\W-\wv)--(\W,\W-\wv) (0,\wc)--(\W,\wc);
\node[anchor=east, font=\footnotesize] at (-0.08,\W-\wv/2) {$p_0$};
\node[anchor=east, font=\footnotesize] at (-0.08,\wc+\we/2) {$\rho_{\mathrm e}$};
\node[anchor=east, font=\footnotesize] at (-0.08,\wc/2) {$X$};
\node[anchor=south, font=\footnotesize] at (\wv/2,\W+0.06) {$p_0$};
\node[anchor=south, font=\footnotesize] at (\wv+\we/2,\W+0.06) {$\rho_{\mathrm e}$};
\node[anchor=south, font=\footnotesize] at (\wv+\we+\wc/2,\W+0.06) {$X$};
\node[anchor=east] at (-0.6,\W/2) {$\Lv=$};
\node[anchor=north] at (\W/2-0.4,-0.35)
{$\Lv=\underbrace{-\gamma\,\kket{0}\bbra{0}+\kket{0}\bbra{K}+\Aee+A_{\mathrm c}}_{A}
+\textcolor{injc}{\gamma\,\kket{\rho_0}\bbra{0}}$};
\end{tikzpicture}
\caption{Block structure of $\Lv$ (Eq.~ \ref{eq:Lblocks}), with Liouville space ordered into the vacuum population $p_0$, the excited block $\rho_{\mathrm{e}}$ and the vacuum--site coherences $X$. The rank-one injection term (red) occupies only the vacuum column, in the excited rows: it is the only block below the diagonal and the only one that depends on $\rho_0$. The remaining blocks form the upper-triangular $A$. Block sizes are schematic.}
\label{fig:blocks}
\end{figure}

\subhead{Observables.} Because $A^{-1}\rho_0$ is linear in $\rho_0$ and $\rho_0$ lives on the $\nin$ input sites, the $\nin^2$ solutions $A^{-1}(|a\rangle\langle b|)$, $a,b\in\mathrm{in}$, give the NESS for \emph{every} possible source. Expectation values reduce further if $A$ is moved onto the observable, that is, in the Heisenberg picture. For any Hermitian $O$ this gives (Section~\ref{si:reduction}),
\begin{equation}
\begin{gathered}
\langle O\rangle_{\mathrm{st}}=\frac{\Tr(X_O\,\rho_0)}{\Tr(Y\rho_0)},\\
X_O=\Pin\,(-A^\dagger)^{-1}(O)\,\Pin,\\
Y=\Pin\,(-A^\dagger)^{-1}(I)\,\Pin.
\end{gathered}
\label{eq:XY}
\end{equation}
$X_O$ and $Y$ are Hermitian $\nin\times\nin$ matrices that depend on the network but not on the source. Once they are known, each source costs $O(\nin^2)$ operations and no solve. For single-particle regime, both follow from solves with $\Aee$ alone (Eq.~ \ref{eq:XYee}). $Y$ is positive definite, with $\Tr(Y\rho_0)=\Tr(\G\rho_0)+1/\gamma$. Physically, this is the mean duration of one injection--exit cycle: the time an excitation spends in the network plus the waiting time in the vacuum.


\section{Numerical Validation}\label{sec:validation}

Section~\ref{si:algorithm} of the Supporting Information gives the full algorithm for applying the theorem to the steady state of the networks described above. Here, we test the method on ensembles of random networks (Section~\ref{si:numerics}). All timings are single-threaded on a 2.1~GHz Intel Xeon core, except one comparison in Section~\ref{si:qcn}, which is stated there.

\begin{figure*}[!tbp]
\centering
\includegraphics[width=\textwidth]{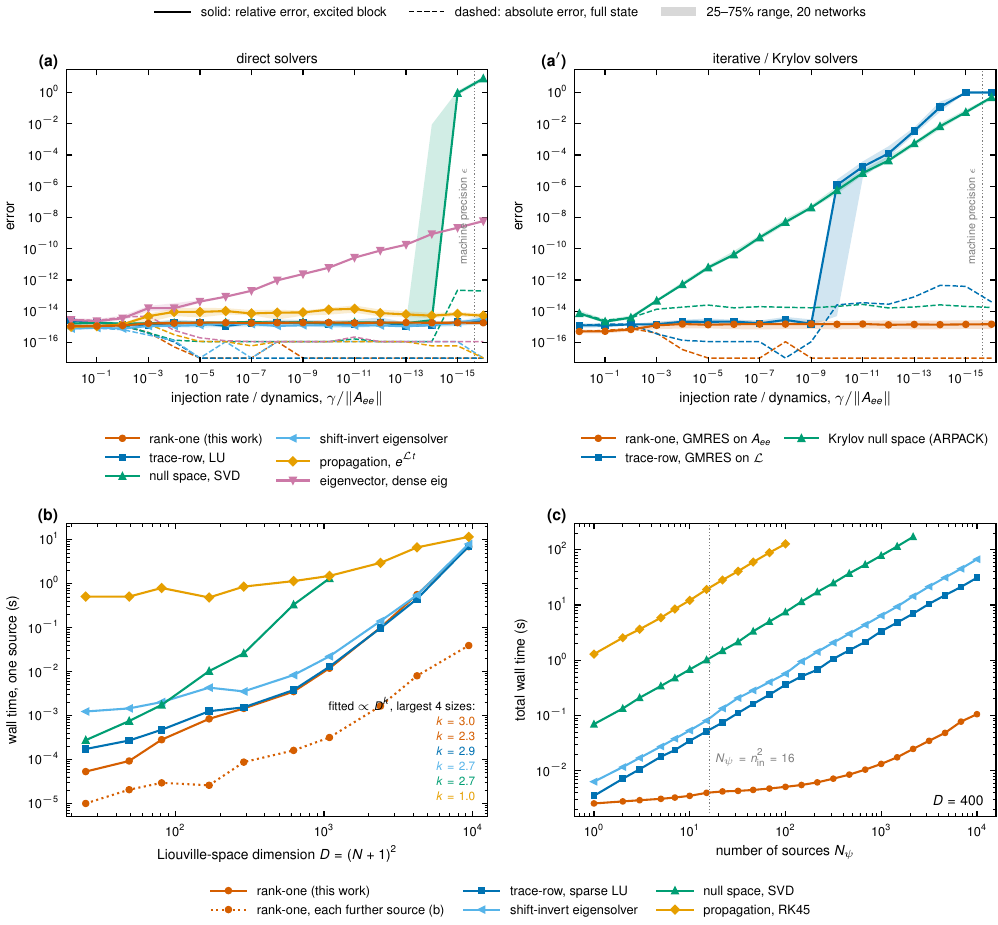}
\caption{Numerical validation on random networks. (a) Error versus stiffness $\gamma/\|\Aee\|$ for direct solvers and (a$'$) for iterative and Krylov solvers. Solid lines: relative error of the excited block; dashed lines: absolute error of the full state; shaded bands: 25--75\% range over 20 networks of $N=6$ sites; vertical line: machine precision $\epsilon$. (b) Wall time for one source versus the Liouville-space dimension; the dotted line is the cost of each further source with the rank-one method. (c) Total wall time versus the number of sources at $D=400$; the dotted line marks $\Npsi=\nin^2=16$. ``Trace-row'' replaces the vacuum-population row; the null-space curve in (c) uses a dense SVD.}
\label{fig:validation}
\end{figure*}

\subhead{Accuracy.} Figure~\ref{fig:validation}(a) shows the error of several solvers as the stiffness ratio $\gamma/\|\Aee\|$ decreases from 1 to $10^{-16}$, for 20 random networks of $N=6$ sites, against a reference computed in 70-digit arithmetic. The rank-one method stays at ${\sim}10^{-15}$ over the whole range, because $\gamma$ never enters the factorized matrix. Trace-row replacement, shift-invert eigensolvers and dense matrix exponentials are equally accurate. The eigenvector of a dense eigendecomposition degrades to ${\sim}10^{-8}$, and the null vector from an SVD fails at $\gamma/\|\Aee\|\approx10^{-15}$--$10^{-16}$, where the exact point depends on the LAPACK build. Iterative solvers, which large networks require, fail earlier [Figure~\ref{fig:validation}(a$'$)]: the generalized minimal residual method (GMRES)\cite{GMRES} on the trace-row system fails below $10^{-9}$ and ARPACK\cite{ARPACK} degrades steadily, whereas GMRES on $\Aee$ stays at $10^{-15}$. The accuracy advantage of the rank-one method is therefore over eigenvector, null-space and iterative solvers on $\Lv$, not over a direct trace-row solver; over the latter, the advantage is cost.

\subhead{Stiffness in a real complex.} Photosynthetic complexes under sunlight reach this regime. For LH2, $\gamma=14~\mathrm{s^{-1}}$.\cite{ZerahHarush2023} A bound on $\|\Aee\|$ follows from the published rates, without any calculation. Every standard matrix norm is at least the largest diagonal entry in magnitude. For the coherence $|i\rangle\langle j|$, $i\neq j$, and with dephasing and transfer jumps only, this entry is $-i(h_{ii}-h_{jj})-(\Gamma_{ii}+\Gamma_{jj})/2$, where $\Gamma$ is the total loss operator of Eq.~ \ref{eq:Aee}. With dephasing of rate $\gamma_\phi$ on every site, its real part is at most $-\gamma_\phi$. Hence $\|\Aee\|\geq\gamma_\phi$, and the physiological value $\gamma_\phi=10~\mathrm{ps^{-1}}$ (Ref.~ \citenum{ZerahHarush2023}) gives $\gamma/\|\Aee\|\leq1.4\times10^{-12}$. The imaginary part, the splitting between the $Q_y$ and Soret bands of order $10^4~\mathrm{cm^{-1}}$, lowers the ratio below $10^{-14}$. LH2 under sunlight therefore lies well inside the range where iterative solvers on $\Lv$ fail, and close to where the SVD fails.

\subhead{Cost.} For a single source, the rank-one and trace-row methods cost the same (7.0~s versus 7.1~s at $D=9409$), since both factorize a sparse matrix of nearly the same size [Figure~\ref{fig:validation}(b)]. The difference appears from the second source on. Each further source costs 0.039~s with the rank-one method, against a new factorization for every other method. For $10^4$ sources at $D=400$, the rank-one method takes 0.11~s, trace-row replacement 31~s and a shift-invert eigensolver 68~s [Figure~\ref{fig:validation}(c)]. The measured curves follow the model of Figure~\ref{fig:model}(b) (Section~\ref{si:numerics}).

\section{Example: Training Quantum Classification Networks}\label{sec:applications}\label{sec:qcn}

\begin{figure*}[!tb]
\centering
\includegraphics[width=\textwidth]{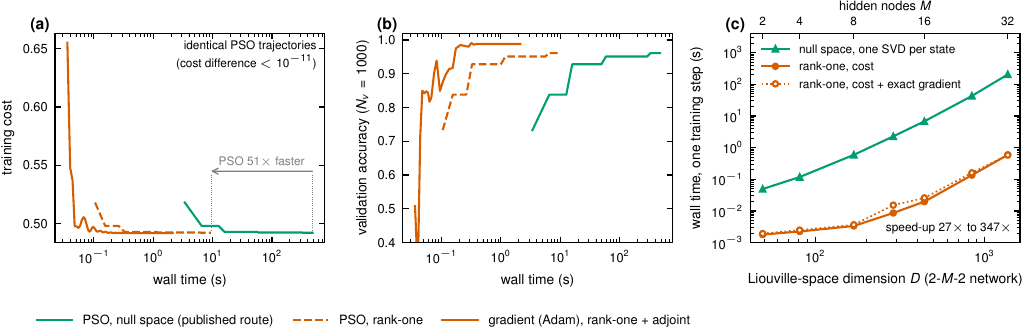}
\caption{Training a QCN on the overlap task (2-4-2 network, $N_{\mathrm{TS}}=40$). (a) Training cost versus wall time for PSO with the null-space route, PSO with the rank-one route, and gradient descent (Adam) with the exact gradient of Eq.~ \ref{eq:qcngrad}. The two PSO curves agree to within $10^{-11}$. (b) Validation accuracy on 1000 vectors versus wall time for the same runs. (c) Wall time of one cost evaluation over the 40 training vectors versus the Liouville-space dimension $D$, for 2-$M$-2 networks ($M$ on the top axis): null-space route (one SVD per vector), rank-one route, and rank-one route with the exact gradient.}
\label{fig:qcn}
\end{figure*}

A QCN is a direct example of the many-sources problem.\cite{Lorber2024} The scheme is described in Section~\ref{si:qcn}; here it suffices that a QCN satisfies (M1)--(M3) and conditions (i)--(iii), so Theorem~\ref{thm:main} applies. Training a QCN means finding a Hamiltonian $H$ that minimizes a distance-based cost. Input vectors $\psi$ are injected into the network as pure sources, $\rho_0=|\psi\rangle\langle\psi|$, on the input nodes, and $H$ is adjusted iteratively as the cost changes. The network has $L$ input nodes, so $\nin=L$, $M$ hidden nodes and $N_c$ exit nodes. The cost depends on the steady-state currents at the exit nodes, $J_r=\gamma_{\mathrm{out}}\langle r|\rhoss|r\rangle$, with $\gamma_{\mathrm{out}}$ the exit rate, and the predicted class of $\psi$ is the exit node with the largest current. A training set contains $N_{\mathrm{TS}}$ vectors.

Since the Liouvillian depends on $\psi$ through the Lindblad injection jump operator $V_{\mathrm{inj}}$, the published route builds a Liouvillian and finds its null space for every training vector, which means $N_{\mathrm{TS}}$ null-space calculations per evaluation of the cost.\cite{QCNcode} The rank-one route needs one sparse LU factorization per Hamiltonian. Here $\gamma$ is comparable to the internal rates, so the problem is not stiff and we factorize $A$ directly. The currents then follow from Eq.~ \ref{eq:XY} with $O=K_r$ (Section~\ref{si:reduction}),
\begin{equation}
\begin{gathered}
J_r[\psi]=\frac{\psi^\dagger X_r\,\psi}{\psi^\dagger Y\psi},\\
X_r=\Pin\,(-A^\dagger)^{-1}(K_r)\,\Pin,\\
K_r=\gamma_{\mathrm{out}}|r\rangle\langle r|.
\end{gathered}
\label{eq:qcncurrent}
\end{equation}
Because the cost uses currents normalized to the total exit current, $\Tr(Y\rho_0)$ cancels (Section~\ref{si:qcn}), and the $L(L+1)/2$ forward solves of Algorithm~\ref{alg:rankone} (lines 23--25) give every training or validation vector at $O(L^2)$ operations and no further solve (lines 27--29).

The same factorization gives the exact gradient of the cost. Let $\theta$ be any parameter of $H_{\mathrm{e}}$. Differentiating $(-A)^{-1}$ gives $\partial_\theta(-A)^{-1}=(-A)^{-1}(\partial_\theta A)(-A)^{-1}$, and the quotient rule applied to $J_r=\Tr[K_r(-A)^{-1}\rho_0]/\Tr(Y\rho_0)$ gives
\begin{equation}
\begin{gathered}
\begin{aligned}
\partial_\theta J_r={}&\frac{1}{\Tr(Y\rho_0)}\,\Tr\big[(-A^\dagger)^{-1}(K_r-J_rI)\\
&\times(\partial_\theta A)\,(-A)^{-1}\rho_0\big],
\end{aligned}\\
\partial_\theta A=-i\,[\partial_\theta H_{\mathrm{e}},\,\cdot\,].
\end{gathered}
\label{eq:qcngrad}
\end{equation}
By linearity, $(-A^\dagger)^{-1}(K_r-J_rI)$ combines the adjoint solutions $(-A^\dagger)^{-1}(K_r)$ and $(-A^\dagger)^{-1}(I)$, already computed for $X_r$ and $Y$. For a real input, $(-A)^{-1}\rho_0$ is a combination of the $L(L+1)/2$ stored solutions $(-A)^{-1}(|a\rangle\langle b|+|b\rangle\langle a|)$. A full training step, cost and gradient over the whole training set, therefore takes one LU factorization and $N_c+L(L+1)/2$ solves, independent of $N_{\mathrm{TS}}$. Eq.~ \ref{eq:qcngrad} is not specific to QCNs: with $K_r$ replaced by any observable $O$, it gives the exact gradient of any steady-state expectation value with respect to any parameter of $H_{\mathrm{e}}$. Steady-state properties can therefore be optimized with gradient-based methods.

We test this on the first example of Ref.~ \citenum{Lorber2024}, in which inputs are classified by their mean overlap with two groups of $N_G=20$ random real vectors. The network is 2-4-2, with $N_{\mathrm{TS}}=40$ training vectors and 1000 validation vectors (Figure~\ref{fig:qcn}). With particle-swarm optimization (PSO),\cite{PSO} as in the original work, the null-space and rank-one routes follow the same trajectory, so the difference in time comes from the steady-state calculation alone: 482~s versus 9.4~s, a speedup of 51. Gradient descent with the Adam optimizer\cite{Adam} and the exact gradient of Eq.~ \ref{eq:qcngrad} reaches the final PSO cost after 36 iterations (0.17~s) and a slightly lower cost after 600 iterations (2.1~s), against 150 PSO iterations of 25 particles each. The validation accuracies (0.96 after PSO, 0.99 after gradient descent) are consistent with those reported for this example.\cite{Lorber2024} The speedup grows with network size [Figure~\ref{fig:qcn}(c)], from 27 at $D=49$ to 260--350 for $D\geq289$ ($M\geq12$). The speedup stops growing because the Hamiltonian couples every hidden node to every other one, so the sparse LU factors fill in (Section~\ref{si:qcn}).

\section{Conclusions}\label{sec:discussion}

The steady state of a source-driven open quantum network has an exact rank-one structure. The Liouvillian depends on the injected state only through the term $\gamma\kket{\rho_0}\bbra{0}$, and the NESS is $\rhoss\propto A^{-1}\rho_0$ if and only if the network has no dark or trapped states (Theorem~\ref{thm:main}). Eliminating the vacuum leaves $\Aee$, which contains neither the source nor $\gamma$. One factorization therefore serves every source, every observable is a ratio of two small forms on the input nodes, and exact gradients cost one extra adjoint solve. The weak-injection limit is no longer stiff, a regime that photosynthetic complexes under sunlight reach, so for weakly driven systems we recommend this formulation regardless of how many sources are needed.


\begin{acknowledgement}
 This research was supported by the Israel Science Foundation (grant No. 2120/24). The authors used two large language model tools in this work: ChatGPT (OpenAI) and Claude (Anthropic). ChatGPT was used to check the proof of Theorem~\ref{thm:main}, which the authors conceived. Claude was used to write the Python code for the calculations and figures, based on a source code written by S.L., and to draft and edit the text. The authors tested the code, and reviewed and edited all text and code. They take full responsibility for the content of the publication.
\end{acknowledgement}

\begin{suppinfo}
Vacuum elimination (S1); input-space reduction, observables and the inverse map (S2); random networks, solver settings, hardware and the operation-count model (S3); algorithm and implementation (S4); QCN architecture, training data and optimizer settings (S5) (appended after the references).
\end{suppinfo}

\section*{Data and Code Availability}
The Python code and the data needed to reproduce all results (Figures~\ref{fig:model}--\ref{fig:qcn}) are available at \url{https://github.com/ShmueLorber/rank-1-method} (version 1.2, MIT license).\cite{rankone_code} Figure~\ref{fig:qcn} additionally uses QTN\_Library (\url{https://github.com/ShmueLorber/QTN_Library}, version 1.0).\cite{qtnlibrary_code} The code was written with the assistance of Claude (Anthropic) and tested with the unit tests included in the repository and as described in the Acknowledgement.

\nocite{GolubVanLoan,SuperLU}
\bibliography{refs}

\clearpage
\onecolumn
\begin{center}
{\Large\bfseries Supporting Information}
\end{center}
\vspace{1ex}
\setcounter{section}{0}
\setcounter{equation}{0}
\setcounter{table}{0}
\setcounter{figure}{0}
\setcounter{algorithm}{0}
\renewcommand{\thesection}{S\arabic{section}}
\renewcommand{\theequation}{S\arabic{equation}}
\renewcommand{\thetable}{S\arabic{table}}
\renewcommand{\thefigure}{S\arabic{figure}}
\renewcommand{\thealgorithm}{S\arabic{algorithm}}

\section{Vacuum elimination}\label{si:vacuum}\label{sec:vacuum}

Under assumptions (M1)--(M3), no process in $A$ creates an excitation from the vacuum (that process has been moved into the rank-one term), and no process creates vacuum--site coherences from populations. Ordering Liouville space into the vacuum population, the excited block ($\rho_{ij}$ with $i,j\geq1$), and the vacuum--site coherences, $A$ is therefore block upper-triangular (Eq.~ \ref{eq:Lblocks} and Figure~\ref{fig:blocks} of the main text), where
\begin{equation}
\begin{aligned}
\Aee\rho&=-i[H_{\mathrm{e}},\rho]+\sum_{k\in\mathrm{int}}V_k\rho V_k^\dagger-\tfrac12\{\Gamma,\rho\},\qquad \rho=P_{\mathrm{e}}\rho P_{\mathrm{e}},\\
A_{\mathrm{c}}X&=-i[H,X]-\tfrac12\{\Gamma,X\}-\tfrac{\gamma}{2}\{P_0,X\},\qquad X=P_0XP_{\mathrm{e}}+P_{\mathrm{e}}XP_0,\\
\Gamma&=\sum_{k\in\mathrm{int}\,\cup\,\mathrm{exit}}V_k^\dagger V_k,\qquad K=\sum_{k\in\mathrm{exit}}V_k^\dagger V_k.
\end{aligned}
\label{eq:Aee}
\end{equation}
The excited block $\Aee$ generates the evolution of an excitation inside the network up to the moment it leaves, with $\Gamma$ the total loss operator; it does not contain $\gamma$. The coherence block $A_{\mathrm{c}}$ contains no jump term, because $V_k|0\rangle=0$ for every $k\in\mathrm{int}\cup\mathrm{exit}$, so the coherences decay at a rate of at least $\gamma/2$, are never driven, and vanish in the NESS. The vacuum population decays at rate $\gamma$. Finally, the exit jumps map the excited block onto the vacuum, $\sum_{k\in\mathrm{exit}}V_k\rho V_k^\dagger=\Tr(K\rho)\,P_0$, with $K$ the total exit operator; this is the feed term $\kket{0}\bbra{K}$ in Eq.~ \ref{eq:Lblocks}.

Since the coherences vanish, $\rhoss=\rhoe+p_0P_0$. Projecting $\Lv\rhoss=0$ onto the excited block and using the block structure of Eq.~ \ref{eq:Lblocks} (see Ref.~ \citenum{albert2016geometry} for the four-corners decomposition of the Lindbladian) gives $P_e(\Lv\rhoss)P_e=\Aee\rhoe+\gamma p_0\rho_0=0$. Here $\Aee$ is invertible: $A$ is block upper-triangular, with diagonal blocks $-\gamma$, $\Aee$ and $A_{\mathrm c}$, so $\det A=-\gamma\,\det\Aee\,\det A_{\mathrm c}$. Since $\det A\neq0$ (Theorem~\ref{thm:main}), $\det\Aee\neq0$. Together with normalization, $\Tr\rhoe+p_0=1$, this yields Eq.~ \ref{eq:vacelim} of the main text.

\section{Input-space reduction, observables and the inverse map}\label{si:reduction}\label{sec:reduction}

Because $\rho_0$ is supported on the $\nin$ input sites and $A^{-1}\rho_0$ is linear in $\rho_0$, the NESS for \emph{every} possible source follows, up to normalization, from the $\nin^2$ solutions $A^{-1}(|a\rangle\langle b|)$, $a,b\in\mathrm{in}$. For an incoherent mixture of sources, the unnormalized solutions simply add, so its NESS follows from stored solutions without any further solve. For any Hermitian observable $O$, Eq.~ \ref{eq:ness} gives
\[
\langle O\rangle_{\mathrm{st}}=\Tr(O\rhoss)
=\frac{\Tr\!\big[O\,(A)^{-1}\rho_0\big]}{\Tr\!\big[(A)^{-1}\rho_0\big]}.
\]
The network can be moved from the source onto the observable by moving to the Heisenberg picture, with $A^\dagger$ the adjoint (Heisenberg-picture) superoperator. Hence $\Tr[O\,A\rho]=\Tr[A^\dagger(O)\,\rho]$ for all $O$ and $\rho$, and $\Tr[O\,(-A)^{-1}\rho_0]=\Tr[(-A^\dagger)^{-1}(O)\,\rho_0]$. Since $\rho_0=\Pin\rho_0\Pin$, only the input block of $(-A^\dagger)^{-1}(O)$ contributes, which gives Eq.~ \ref{eq:XY} of the main text.

$Y$ is positive definite: Eq.~ \ref{eq:vacelim} gives $\Tr(Y\rho_0)=\Tr[(-A)^{-1}\rho_0]=\Tr(\G\rho_0)+1/\gamma=1/(\gamma p_0)\geq1/\gamma$ for every source, since $0<p_0\leq1$. Physically, $\Tr(\G\rho_0)$ is the mean time an excitation spends in the network and $1/\gamma$ is the mean waiting time in the vacuum before the next injection. $\Tr(Y\rho_0)$ is thus the mean duration of one injection--exit cycle; it is always positive and at least $1/\gamma$.

Eq.~ \ref{eq:XY} is written with the full $A$. For computation, we write $X_O$ and $Y$ with the excited block $\Aee$ only. By Eq.~ \ref{eq:Lblocks}, the only block of $A$ in the excited rows is $\Aee$, so the excited block of $(-A)^{-1}\rho_0$ is exactly $(-\Aee)^{-1}\rho_0=\G\rho_0$; Eq.~ \ref{eq:vacelim} then fixes its vacuum entry, and its coherences vanish:
\[
(-A)^{-1}\rho_0=\G\rho_0+\frac{1}{\gamma}P_0 .
\]
Decomposing $O$ into vacuum, sites, and coherence parts gives
\begin{equation*}
O=(P_0+P_{\mathrm e})\,O\,(P_0+P_{\mathrm e})=\underbrace{P_0OP_0}_{\langle0|O|0\rangle P_0}+\underbrace{P_{\mathrm e}OP_{\mathrm e}}_{O_{\mathrm e}}+\underbrace{P_0OP_{\mathrm e}+P_{\mathrm e}OP_0}_{O_{\mathrm c}} .
\end{equation*}
Since $(-A)^{-1}\rho_0$ has no coherences, $O_{\mathrm c}$ does not contribute to the trace, and since $P_0P_{\mathrm e}=0$, the excited part of $O$ sees only $\G\rho_0$ and the vacuum part only $P_0/\gamma$. Hence
\[
\Tr\big[O(-A)^{-1}\rho_0\big]=\Tr\big[O_{\mathrm e}\,\G\rho_0\big]+\frac{\langle0|O|0\rangle}{\gamma}
=\Tr\big[\G^\dagger(O_{\mathrm e})\,\rho_0\big]+\frac{\langle0|O|0\rangle}{\gamma}\Tr\rho_0 .
\]
In the first equality we used $\Tr\big[P_0OP_0\,\tfrac{1}{\gamma}P_0\big]=\tfrac{1}{\gamma}\Tr\big[|0\rangle\langle0|O|0\rangle\langle0|\big]=\tfrac{1}{\gamma}\langle0|O|0\rangle$, and in the last equality the definition of the adjoint, $\Tr[O_{\mathrm e}\,\G\rho_0]=\Tr[\G^\dagger(O_{\mathrm e})\,\rho_0]$, and $\Tr\rho_0=1$. Since $\rho_0=\Pin\rho_0\Pin$, the cyclicity of the trace gives $\Tr(B\rho_0)=\Tr(\Pin B\Pin\,\rho_0)$ for any operator $B$, so both terms reduce to the input block:
\begin{equation}
X_O=\Pin\Big[\G^\dagger(O_{\mathrm e})+\frac{\langle0|O|0\rangle}{\gamma}\Big]\Pin,\qquad
Y=X_I=\Pin\,\G^\dagger(I_{\mathrm e})\,\Pin+\frac{1}{\gamma}\,\Pin,\qquad
\G^\dagger=(-\Aee^\dagger)^{-1}.
\label{eq:XYee}
\end{equation}
For an observable on the sites, $\langle0|O|0\rangle=0$ and $X_O$ reduces to $X_O=\Pin\G^\dagger(O)\Pin$. These are the observables used in the main text.

\subhead{Inverse map.} Conversely, a target steady state fixes its source, $\rho_0=-A\rhoss/(\gamma p_0)$ with $\gamma p_0=\Tr(-A\rhoss)$, and the target is reachable if and only if $-A\rhoss$ is positive semidefinite and supported on the input sites. Source and steady state are therefore in one-to-one correspondence: up to normalization, the network is a fixed linear map from the injected state to its steady state, and every reachable target has exactly one source.

\section{Random networks, solvers, hardware and the operation-count model}\label{si:numerics}

All data and figures are produced by the scripts in the code repository,\cite{rankone_code} which also holds every parameter and random seed. We set $\hbar=1$; energies and rates are in units of the coupling scale of $H_{\mathrm e}$.

\subhead{Random networks.} The accuracy test [Figure~\ref{fig:validation}(a,a$'$)] used 20 networks of $N=6$ sites with fully connected Hamiltonians drawn from the Gaussian unitary ensemble, $H_{\mathrm e}=(Z+Z^\dagger)/(2\sqrt2)$, where the real and imaginary parts of the entries of $Z$ are independent standard normal variables. Every site dephased at rate $\gamma_\phi=0.1$ and decayed to the vacuum at rate $0.01$, and $\lfloor N/3\rfloor=2$ randomly chosen exit sites had an additional exit rate $0.05$. None of the networks had a dark state. Each network received one random pure source on $\nin=2$ input sites. The stiffness was swept by setting $\gamma=s\,\|\Aee\|_2$, with $\|\cdot\|_2$ the spectral norm and $s=10^{0},10^{-1},\dots,10^{-16}$. The timing networks [Figure~\ref{fig:validation}(b,c)] had sparse Hamiltonians: a ring of nearest-neighbour bonds plus $\lfloor N/4\rfloor$ random long-range bonds, with bond amplitudes and on-site energies drawn from the standard normal distribution. The rates were as above, $\gamma=0.1$, and the sources were random pure states on $\nin=4$ input sites. Panel (b) spans $N=4$--$96$ ($D=25$--$9409$); panel (c) uses $N=19$ ($D=400$) and $10^4$ sources.

\subhead{Solvers.} The rank-one method factorized $-\Aee$ once by sparse LU and obtained each NESS from Eq.~ \ref{eq:vacelim}; in Figure~\ref{fig:validation}(c), the first $\nin^2$ sources were solved with the stored factors and every further source was assembled from these solutions. Trace-row replacement replaced the vacuum-population row of $\Lv$ by the trace functional and solved the system by LU, dense in panel (a) and sparse, refactorized for every source, in panels (b,c). The null space was the right singular vector of the smallest singular value of the dense $\Lv$, the dense eigenvector that of the eigenvalue of smallest modulus, and the shift-invert eigensolver returned the eigenvalue nearest $\sigma=10^{-14}$ ($10^{-12}$ in panels b,c). GMRES (relative tolerance $10^{-14}$, restart 200, no preconditioner) and unshifted ARPACK (tolerance $10^{-14}$) were run on the systems named in Figure~\ref{fig:validation}(a$'$). Propagation started from the vacuum: in panel (a), the exact matrix exponential was evaluated at 50 times the longer of the injection time $1/\gamma$ and the loss time $100$; in panels (b,c), an adaptive Runge--Kutta (RK45) integrator with relative and absolute tolerances $10^{-8}$ and $10^{-12}$ ran to $t=200/\gamma$, without a stationarity test. Every solution was normalized to unit trace and replaced by its Hermitian part before comparison.

\subhead{Error metric.} Solid lines in Figure~\ref{fig:validation}(a,a$'$) show the relative trace-norm error of the excited block, $\|\rhoe-\rhoe^{\mathrm{ref}}\|_1/\|\rhoe^{\mathrm{ref}}\|_1$. Every observable on the sites is linear in $\rhoe$, whose weight $1-p_0$ vanishes as $\gamma\to0$; the absolute error of the full state (dashed lines) is therefore dominated by $p_0$ and hides errors in $\rhoe$. The reference solves the trace-row system in 70-digit arithmetic, starting from the same float64 matrix entries, so that it solves the same problem as the float64 solvers.

\subhead{Timings.} All timings used one core of a 2.1~GHz Intel Xeon with a single BLAS thread and are medians of three repeats after one warm-up call (panel b); in panel (c), each curve is the median of three complete runs, without a separate warm-up call. Matrix assembly was excluded, so what was timed is the work that each method repeats for every source. In panel (b), a method that exceeded 60~s was not run at larger sizes, and the dense SVD was run only up to $D=1700$; in panel (c), a method was stopped after 120~s. A dense SVD costs about 80~ms and an RK45 propagation about 1.3~s per source, so both reach fewer sources in panel (c). The exponents fitted to the four largest sizes in panel (b) are close to 3 for the LU-based methods, steeper than the $D^2$ of the model, because the fill of the sparse LU factors of $\Aee$ grows from about 2 at $D=25$ to about 230 at $D=9409$.

\subhead{Operation-count model.} Figure~\ref{fig:model} counts floating-point operations. Dense linear algebra uses the standard counts:\cite{GolubVanLoan} $\tfrac23D^3$ for an LU factorization, $2D^2$ for a solve with stored factors and $20D^3$ for a null vector from an SVD or eigendecomposition. The sparse constants are assumed rather than measured: $\Lv$ has $z=3.4D$ nonzeros, a factorization costs $D^2$, the factors hold ten times as many nonzeros as the matrix, so a solve costs $20z$, a Krylov null-space solver needs 80 matrix--vector products ($2z$ each) per source, and RK45 propagation needs $1+6\times200=1201$ products per source (200 steps, no rejected steps). The rank-one method costs one factorization and $\min(\Npsi,\nin^2)$ solves, and each further source costs the smaller of one solve and the $2\nin^2D$ operations of recombining stored solutions. The observables-only variant, with $N_O=2$, costs one factorization, $N_O+1$ adjoint solves and $2\nin^2(N_O+1)$ operations per source. The factorization and solves of $\Aee$ are charged at dimension $D$ rather than $N^2$, which slightly overstates the rank-one cost. In the dense case the factorization dominates, so the saturation at $\Npsi=\nin^2$ is not visible in Figure~\ref{fig:model}(a). The null-space curve of Figure~\ref{fig:validation}(c) is a dense SVD, whereas Figure~\ref{fig:model}(b) models a Krylov solver.

\section{Algorithm and Implementation}\label{si:algorithm}

Algorithm~\ref{alg:rankone} summarizes the procedure. The expensive step, the sparse lower--upper (LU) factorization of $\Aee$, is done once per network and reused for every source, every observable and every value of $\gamma$. For an observable acting on the sites, eqs~\ref{eq:XY} and \ref{eq:vacelim} give $X_O=\Pin\G^\dagger(O)\Pin$ and $Y=\Pin[\G^\dagger(I_{\mathrm{e}})+1/\gamma]\Pin$, with $\G^\dagger=(-\Aee^\dagger)^{-1}$ (derivation in Section~\ref{si:reduction}), so all solves use the same factors. The matrices can be built by applying $\G$ to each input basis element $|a\rangle\langle b|$, which takes $\nin^2$ forward solves (lines 23--25; $\nin(\nin+1)/2$ for real inputs), or by applying $\G^{\dagger}$ to each observable, which takes one adjoint solve per observable plus one for $Y$ (lines 19--20). Algorithm~\ref{alg:rankone} takes the adjoint route when $N_O+1<\nin^2$.

\begin{algorithm*}[tb]
\caption{Rank-one NESS and steady-state observables for many sources}\label{alg:rankone}
\begin{algorithmic}[1]
\Require $H_{\mathrm{e}}$, internal and exit jump operators, injection rate $\gamma$, sources $\{\rho_0^{(m)}\}_{m=1}^{\Npsi}$ on the input sites; optionally site observables $\{O_j\}_{j=1}^{N_O}$
\State Assemble $\Aee$ (Eq.~ \ref{eq:Aee}) as a sparse $N^2\times N^2$ matrix \Comment{no $\gamma$, no vacuum}
\State Compute the sparse LU factorization $\Aee=LU$ \Comment{once; also gives $\Aee^\dagger=U^\dagger L^\dagger$}
\If{the full steady state is required}
\If{$\Npsi>\nin^2$}
\State Solve $-\Aee\,g_{ab}=|a\rangle\langle b|$ for $a,b\in\mathrm{in}$
\For{$m=1,\dots,\Npsi$}
\State $\G\rho_0^{(m)}=\sum_{ab}(\rho_0^{(m)})_{ab}\,g_{ab}$ \Comment{no solve}
\EndFor
\Else
\For{$m=1,\dots,\Npsi$}
\State Solve $-\Aee\,g^{(m)}=\rho_0^{(m)}$
\EndFor
\EndIf
\For{$m=1,\dots,\Npsi$}
\State Calculate $\Tr(\G\rho_0^{(m)})$; restore the vacuum with Eq.~ \ref{eq:vacelim}
\EndFor
\Else \Comment{observables only}
\If{$N_O+1<\nin^2$}
\For{$O\in\{O_1,\dots,O_{N_O},I_{\mathrm{e}}\}$}
\State Solve $-\Aee^\dagger x_O=O$; \ $X_O=\Pin x_O\Pin$ \Comment{adjoint}
\EndFor
\State $Y=X_{I_{\mathrm{e}}}+\Pin/\gamma$
\Else
\State Solve $-\Aee\,g_{ab}=|a\rangle\langle b|$ for $a,b\in\mathrm{in}$ \Comment{forward}
\State $(X_{O_j})_{ba}=\Tr(O_j\,g_{ab})$, \ $Y_{ba}=\Tr(g_{ab})+\delta_{ab}/\gamma$
\EndIf
\For{$m=1,\dots,\Npsi$}
\State $\langle O_j\rangle^{(m)}=\Tr(X_{O_j}\rho_0^{(m)})/\Tr(Y\rho_0^{(m)})$ \Comment{$O(\nin^2)$, no solve}
\EndFor
\EndIf
\end{algorithmic}
\end{algorithm*}

We implemented the method in Python (SciPy, with SuperLU\cite{SuperLU} for the sparse factorization). The code, including the scripts that generate all figures, is available at \url{https://github.com/ShmueLorber/rank-1-method} (version 1.2, MIT license).\cite{rankone_code}

\section{Quantum classification networks}\label{si:qcn}

\subhead{Networks.} An $L$-$M$-$N_c$ network has $L$ input, $M$ hidden and $N_c$ exit nodes, so that $N=L+M+N_c$ and $D=(N+1)^2$. As in Ref.~ \citenum{Lorber2024}, input nodes couple to every hidden node, hidden nodes to each other and to every exit node, and there are no input--input, input--exit or exit--exit couplings. $H_{\mathrm e}$ is real and symmetric, and its trainable parameters are these hoppings and the on-site energies of all nodes; the 2-4-2 network of Figure~\ref{fig:qcn}(a,b) has $N=8$, $D=81$ and 30 parameters. A real normalized input $\psi$ enters through $V_{\mathrm{inj}}=\sqrt{\gamma}\sum_{i=1}^{L}\psi(i)c_i^\dagger$, so $\rho_0=\psi\psi^{\mathsf T}$ and $\nin=L$, and excitations leave exit node $r$ through $V_r=\sqrt{\gamma_{\mathrm{out}}}\,|0\rangle\langle r|$. We set $\gamma=\gamma_{\mathrm{out}}=1$, which fixes the unit of energy, with no dephasing or other loss. Since $\gamma$ is then of the order of the internal rates, this example factorizes the full $A$ of Eq.~ \ref{eq:rankone} (dimension $D$) rather than $\Aee$; by Theorem~\ref{thm:main} both give the same NESS. Every Hamiltonian met during training satisfied conditions (i) and (iii): the rank-one and null-space costs agreed to within $8.9\times10^{-12}$ for all 3750 PSO evaluations.

\subhead{Data.} The overlap task is Example~I of Ref.~ \citenum{Lorber2024}. Two groups, $g=1,2$, of $N_G=20$ vectors $\phi^g_n=\cos x\,|1\rangle+\sin x\,|2\rangle$, with $x$ uniform in $[0,2\pi)$, form the training set ($N_{\mathrm{TS}}=40$), each vector labeled by its group. The 1000 validation vectors have the same form, with independent uniform angles, and belong to the class of larger mean overlap $\eta_g=N_G^{-1}\sum_n|\langle\phi^g_n|\psi\rangle|^2$ (508 and 492 vectors in the two classes). The predicted class is the exit node of largest current.

\subhead{Cost and gradient.} The cost is
\begin{equation}
\mathcal C=\frac{1}{N_{\mathrm{TS}}}\sum_{g=1}^{2}\sum_{n=1}^{N_G}\sum_{r=1}^{N_c}\big(p_r[\phi^g_n]-\delta_{r,g}\big)^2,\qquad
p_r=\frac{J_r}{\sum_{r'}J_{r'}}.
\label{eq:qcncost}
\end{equation}
This is the cost of Ref.~ \citenum{Lorber2024}, averaged over the training set and written for the currents normalized to the total exit current, which is $\gamma p_0<1$ and would otherwise keep the targets $\delta_{r,g}=1$ out of reach. The normalization cancels $\Tr(Y\rho_0)$ in Eq.~ \ref{eq:qcncurrent}, so $\mathcal C$ needs only $A^{-1}\rho_0$, which for real inputs is a combination of $L(L+1)/2=3$ stored solutions. The gradient follows from Eq.~ \ref{eq:qcngrad} and the chain rule through $p_r$, at the cost of $N_c=2$ adjoint solves per Hamiltonian, and agreed with central finite differences to a relative error of $3\times10^{-9}$.

\subhead{Optimizers.} Both optimizers start from the same random Hamiltonian $H^{(0)}$, with parameters of scale 0.5. PSO used a global-best swarm of 25 particles for 150 iterations, with inertia weight 0.9 and cognitive and social coefficients 0.5 and 0.3. As in the published code, the swarm searched the full $N^2=64$-entry parameter vector of $H_{\mathrm{e}}$, of which 30 entries are free; the particles were drawn uniformly in $[-5,5]$ for every entry and confined to that box, and one particle was placed at $H^{(0)}$. The two routes used the same random seed, so their swarms coincide: at every iteration they found the same best position, and their final cost was 0.4923 (validation accuracy 0.961). Adam ran independently of PSO, without bounds, with learning rate 0.05, $\beta_1=0.9$, $\beta_2=0.999$, $\epsilon=10^{-8}$ and a fixed 600 steps. It reached the final PSO cost after 36 steps (0.17~s) and ended at 0.4920 (2.1~s; validation accuracy 0.988).

\subhead{Timing.} All Figure~\ref{fig:qcn} timings are single-threaded, as in Section~\ref{si:numerics}. In Figure~\ref{fig:qcn}(a,b), each optimization was run once per route; the wall time accumulates from the start of the optimization and includes the assembly of the Liouvillian for every candidate Hamiltonian, and validation accuracies were computed afterwards from the stored best positions. The null-space route follows the published code,\cite{QCNcode} except that the source-independent part of the Liouvillian is assembled once per Hamiltonian rather than once per vector, which favors that route. Evaluating the 1000 validation vectors takes 3.05~s with the null-space route (one evaluation) and 1.9~ms with the rank-one route (mean of 20 consecutive evaluations). Figure~\ref{fig:qcn}(c) times one cost evaluation over the 40 training vectors for a random Hamiltonian at each $M$. The rank-one time is the median of repeated calls (up to 20, stopping after 2~s once three calls are done). The null-space time is one pass over the 40 training vectors, or over three vectors scaled to 40 for $D\geq841$ since its cost does not depend on the vector, plus the median time to assemble the Liouvillian. No separate warm-up call was made, and repeated sweeps differ by up to about 25\% at a given $D$, so we quote the speed-up as a range. For comparison, we also timed a standard sparse direct route, which replaces the vacuum-population row of the Liouvillian by the trace functional and computes a new sparse LU factorization for every training vector. This comparison was run single-threaded on one core of an Intel Core Ultra 7 155U laptop, timing both routes in the same run with the same protocol as the rank-one route above. The rank-one route is faster than the sparse direct route by a factor of 15 at $D=49$, 27 at $D=169$, 39 at $D=441$ and 34 at $D=1369$. This is close to the bound $N_{\mathrm{TS}}=40$, since the rank-one route needs one factorization instead of one per vector. The speedup is 27 at $D=49$ ($M=2$), 52 at $D=81$, 176 at $D=169$, 263 at $D=289$, and between 317 and 347 for $D\geq441$ ($M\geq16$). It saturates because the hidden layer is coupled all-to-all, so the sparse LU factors fill in: at $M=32$ they hold 17 times as many nonzero entries as $A$.

\end{document}